\documentclass[conference]{IEEEtran}
\IEEEoverridecommandlockouts

\usepackage{amsmath,amssymb,amsfonts,amsthm}
\usepackage{bm}
\usepackage{dsfont}
\usepackage{caption}
\usepackage{subcaption}
\usepackage{graphicx}
\usepackage{booktabs}
\usepackage{tabularx}
\usepackage{xcolor}
\usepackage{caption}
\usepackage{amsmath,tikz,,fontawesome5}
\usetikzlibrary{arrows.meta,calc}

\usepackage{setspace}
\usepackage{enumitem}
\usepackage{float}
\usepackage{stfloats}
\usepackage{comment}
\usepackage{balance}

\usepackage[ruled,vlined]{algorithm2e}

\usepackage{cite}

\usepackage{hyperref}
\usepackage[capitalise,nameinlink]{cleveref}

\def\B{{\mathbf B}}

\theoremstyle{plain}

\newtheorem{theorem}{Theorem}

\theoremstyle{definition}

\newtheorem{definition}{Definition}
\newtheoremstyle{assumptionstyle}
  {3pt}          
  {3pt}          
  {\normalfont}  
  {}             
  {\itshape}     
  {.}            
  {0.5em}        
  {}             
\theoremstyle{assumptionstyle}
\newtheorem{assumption}{Assumption}

\crefname{theorem}{Thm.}{Thms.}
\crefname{prop}{Prop.}{Props.}
\crefname{lemma}{Lem.}{Lems.}
\crefname{corollary}{Cor.}{Cors.}
\crefname{definition}{Def.}{Defs.}
\crefname{section}{Sec.}{Secs.}
\crefname{figure}{Fig.}{Figs.}
\crefname{problem}{Prob.}{Probs.}
\crefname{appendix}{App.}{Apps.}
\crefname{equation}{Eq.}{Eqs.}
\crefname{algorithm}{Alg.}{Algs.}
\crefname{algocf}{Alg.}{Algs.}
\crefname{table}{Tab.}{Tabs.}
\crefname{remark}{Rem.}{Rems.}
\crefname{example}{Ex.}{Exs.}
\crefname{assumption}{Ass.}{Asss.}

\title{
Causal Semantic Communications via \\ 
Constructive Abstractions 
\vspace{-0.80cm}}
\author{
\IEEEauthorblockN{
Giuseppe Di Poce\IEEEauthorrefmark{1},
Gabriele D'Acunto\IEEEauthorrefmark{2}\IEEEauthorrefmark{3},
Emilio Calvanese Strinati\IEEEauthorrefmark{1},
Sergio Barbarossa\IEEEauthorrefmark{2}, and
Paolo Di Lorenzo\IEEEauthorrefmark{2}\IEEEauthorrefmark{3}
}
\IEEEauthorblockA{
\IEEEauthorrefmark{1}CEA Leti, University Grenoble Alpes, 
38000, Grenoble, France.\\
\IEEEauthorrefmark{2}DIET Department, Sapienza University of Rome, 
Via Eudossiana 18, Rome, Italy.\\
\IEEEauthorrefmark{3}National Inter-University Consortium for 
Telecommunications (CNIT), Parma, Italy.
}
\vspace{-0.8 cm}
\thanks{\scriptsize This work was funded by SNS JU project 6G-GOALS-EU’s Horizon program (No.101139232), 
SNS JU 6GARROW (Horizon, n. 101192194), and the
French government (2030 ANR, ref. 22-PEFT-0010).}}

\begin{document}
\maketitle
\begin{abstract}
Semantic Communications (SC) prioritize 
the transmitted information by its
relevance to the recipient rather than by bit-level fidelity.
The Information Bottleneck (IB) formalizes the principle of relevance with respect to a target variable,
but cannot distinguish causal effects from spurious
correlations. This limitation becomes critical when the
receiver must reason about, or intervene on, a target
variable rather than merely predict it.
To address this limitation, we propose Causal Semantic Communication (CSC), a source-coding scheme grounded in the Constructive Linear Causal Abstraction (CLCA) framework. Exploiting interventional regimes, CSC learns in closed-form a CLCA that preserves the causal mechanism governing the target variable, while compressing the fine-grained model to be transmitted over a noisy wireless channel.
Applied to a control task on synthetic data, CSC generalizes
under distribution shifts and hidden latent confounders, while canonical IB fails. 
This highlights the benefit of moving beyond purely associational, prediction-oriented source compression in SC systems.
\end{abstract}
\vspace{0.1 cm}
\begin{IEEEkeywords}
Semantic Communication, 6G, Causal Information Bottleneck, Constructive Linear Causal Abstraction.
\end{IEEEkeywords}

\vspace{-0.25 cm}
\section{Introduction}

Semantic Communications (SC) \!\cite{strinati20216g}\! represents a paradigm shift toward meaning-oriented communication systems, envisioned as
key enablers of future 6G networks, prioritizing the information relevant to the recipient.   
Data-driven\!\cite{o2017introduction}\! and model-based\!\cite{cai2025end}\! approaches have been proposed to characterize the extraction of semantic meaning, evaluating its effectiveness with respect to the 
physical channel impairments and the requirements of a target application.
\noindent \!Although effective, these approaches characterize relevance through mutual information and distribution divergence 
objectives, operating inherently at an associational level. 
Consequently, they cannot generally 
disentangle genuine causal relations within the data and handle spurious correlations induced by latent confounders, potentially compromising generalization under distribution shifts.
\noindent This limitation becomes particularly critical when the target application requires to reason and control, 
rather than 
merely predict. In this context, 
preserving statistical dependencies is insufficient, 
calling for a notion of \textit{semantic relevance} grounded in the causal 
mechanisms governing the observed data-generating process, beyond the purely associational level.
\\
\noindent \textbf{Related Works.} 
The notion of relevance of a signal with respect to a target variable has been characterized within the Information Bottleneck (IB) paradigm\!\cite{tishby1999information}. Formulated as a variational problem within
rate-distortion theory\!\cite{cover1999elements}, it yields a set of self-consistent equations solved through a generalization of 
the
Blahut--Arimoto algorithm\!\cite{tishby1999information}, and admits
a closed-form solution as a noisy linear projection
in the 
Gaussian setting\!\cite{chechik2003information,pezone2022goal}.
\!In this spirit,\!\cite{shao2021learning}\! addresses task-oriented
communication 
through a variational approximation of the
rate-distortion trade-off, parametrizing the intractable 
encoder-decoder
distributions via deep-neural-networks.
Moving beyond associational measures,~\cite{simoes2024causal}\!
introduces a Causal-IB framework
for discrete random variables, reformulating the IB objective
in terms of causal information gain\!\cite{simoes2024fundamental}. 
Notably, within a SC system,~\cite{wheeler2025conceptual} propose a learnable causal-reasoning module to 
transmit semantic features based on their causal influence on the target tasks, reducing communication overhead.
\noindent However, the pursuit of source compression schemes preserving the underlying causal mechanisms within a communication medium remains an open research question.

\noindent \textbf{Contributions.}
 In this paper, we address the latter problem and introduce Causal Semantic Communication (CSC), a paradigm grounded in the causal abstraction framework \cite{beckers2019abstracting} 
 handling the presence of latent confounders.
 Specifically, we consider multiple interventional regimes, feasible in the communication setting, to extract genuine cause-effect relationships at the transmitter level and then compress this causal knowledge via a constructive linear causal abstraction (CLCA, \cite{massidda24a,dacunto2025calsep}).
 Ultimately, this enables the recipient to perform causal control over the
received semantic representation.
Notably, we derive a closed-form solution to the CLCA learning problem and an invariant causal decoder, upon which we formulate a minimum-cost intervention problem at the receiver. The optimal intervention admits a water-filling solution governed by the causal effects encoded in the received semantic representation. Finally, numerical experiments in a synthetic setting demonstrate improved generalization under distribution shifts in the presence of latent confounding, compared with the purely associational Gaussian IB baseline.

\noindent \textbf{Notation.} Uppercase letters $A$ denote random vectors, with realizations 
$a$. Bold uppercase symbols denote matrices. The covariance of $A$ is 
denoted by $\boldsymbol{\Sigma}_a$; calligraphic $\mathcal{A}$ denote sets. The image and kernel are denoted by 
$\operatorname{Im}(\cdot)$ and $\ker(\cdot)$. 

\section{Causal Models And Abstraction}
\label{sec:background}
\vspace{0.1 cm}

A Markovian structural causal model (SCM, \cite{pearl2009causality}) 
$\mathcal M$ is specified by a tuple 
$\langle\mathcal U,\mathcal X,\mathcal F,P_{\mathcal U}\rangle$ 
and induces a directed acyclic graph (DAG) 
$\mathcal G_{\mathcal M}$, where: 
\!(i)\! $\mathcal X$ is a finite set of endogenous variables; 
\!(ii)\! $\mathcal U\!=\!\{U_i\}_{i=1}^{|\mathcal X|}$ is a set of 
exogenous variables; 
\!(iii)\! $\mathcal F\!=\!\{f_i\}_{i=1}^{|\mathcal X|}$ is a set of 
structural equations (mechanisms) determining each endogenous variable 
$X_i\!\in\!\mathcal X$ according to 
$X_i\!=\!f_i(\mathrm{Pa}(i),U_i)$, where 
$\mathrm{Pa}(i)\!\subseteq\!\mathcal X\!\setminus\!\{X_i\}$ 
denotes the set of 
parents of $X_i$; 
(iv) $P_{\mathcal U}\!$ 
is a joint distribution over the mutually independent 
exogenous variables.
\noindent $\mathcal G_{\mathcal M}$ has node set 
$\mathcal X\cup\mathcal U$, with directed edges encoding 
the causal dependencies in $\mathcal F$. 
\noindent In absence of causal sufficiency, the endogenous variables may be partially 
observed, with a subset $\mathcal Z\!\subset\!\mathcal X$ 
acting as unobserved latent confounders with no endogenous parents. 
The 
projection of $\mathcal G_{\mathcal M}$ onto 
the observed endogenous variables $\mathcal X\setminus\mathcal Z$ 
yields an acyclic directed mixed graph (ADMG) 
$\overline{\mathcal G}_{\mathcal M}$, encoding causal 
dependencies through directed edges and latent confounding 
through bidirected edges \cite{richardson2003markov}.

\noindent We next introduce two fundamental operations on SCMs.

\vspace{-0.15 cm}
\begin{definition}[\textbf{Intervention}]
\label{def:intervention}
Given an SCM $\mathcal M$, an intervention is an 
operation, denoted by the $\mathrm{do}(X_i\!=\!x_i^{(m)})$
operator\!\cite{pearl2009causality}, that modifies the structural mechanisms of a subset of endogenous variables. 
The $m$-th interventional protocol induces a
post-interventional SCM
$\mathcal M^{(m)}\!=\!
\langle\mathcal U,\mathcal X,\mathcal F^{(m)},
P_{\mathcal U}^{(m)}\rangle$. 
\end{definition}
\vspace{-0.35 cm}
\begin{definition}[\textbf{Causal Abstraction}]
\label{def:abstraction}
Given two SCMs \!$\mathcal M_l$\! and \!$\mathcal M_h$\!
describing the same system at different 
granularity, a \emph{causal abstraction} is a surjective mapping from
the fine-grained (low-level) model $\mathcal M_l$
to the coarse (high-level) model $\mathcal M_h$
that preserves causal consistency with respect to
interventional distributions.
\noindent Intuitively, 
consistency requires that
intervening on the low-level model and subsequently
abstracting yields the same distribution as abstracting
first and intervening on the high-level model \cite{beckers2019abstracting}.
\noindent We refer the reader to \cite{zennaro2022abstraction}
for a more detailed introduction to causal abstractions. 
\end{definition}
\vspace{-0.1 cm}
\noindent In this work, we focus on 
CLCA\!\cite{massidda24a}, mapping $n_l$ 
observed low-level variables into an $n_h$-dimensional 
bottleneck representation with $n_h\!<\!n_l$, through 
a surjective linear 
mapping 
$\!v(\cdot)\!:\!\mathbb{R}^{n_l}\!\rightarrow\!\mathbb{R}^{n_h}$.
The constructivity of the abstraction requires that each 
observed low-level variable is assigned to exactly one block 
within the coarse representation, and that each high-level 
variable is associated with at least one observed low-level 
variable. Furthermore, following the Semantic Embedding 
Principle (SEP)\!\cite{dacunto2025calsep}, we constrain the resulting 
abstraction matrix $\mathbf{V}\!\in\!\mathbb{R}^{n_l\times n_h}$ to lie on the Stiefel manifold as:
\vspace{-0.15 cm}
\begin{equation}
\mathbf{V}\in\mathrm{St}(n_l,n_h)\triangleq
    \left\{\mathbf{V}\in\mathbb{R}^{n_l\times n_h}:   \mathbf{V}^{\top}\mathbf{V}=\mathbf{I}_{n_h}\right\}.
    \label{eq:stiefel}
\end{equation}
\noindent Together, these key concepts lay the foundations 
for the design of CSC, detailed in the 
next section.

\vspace{-4pt}
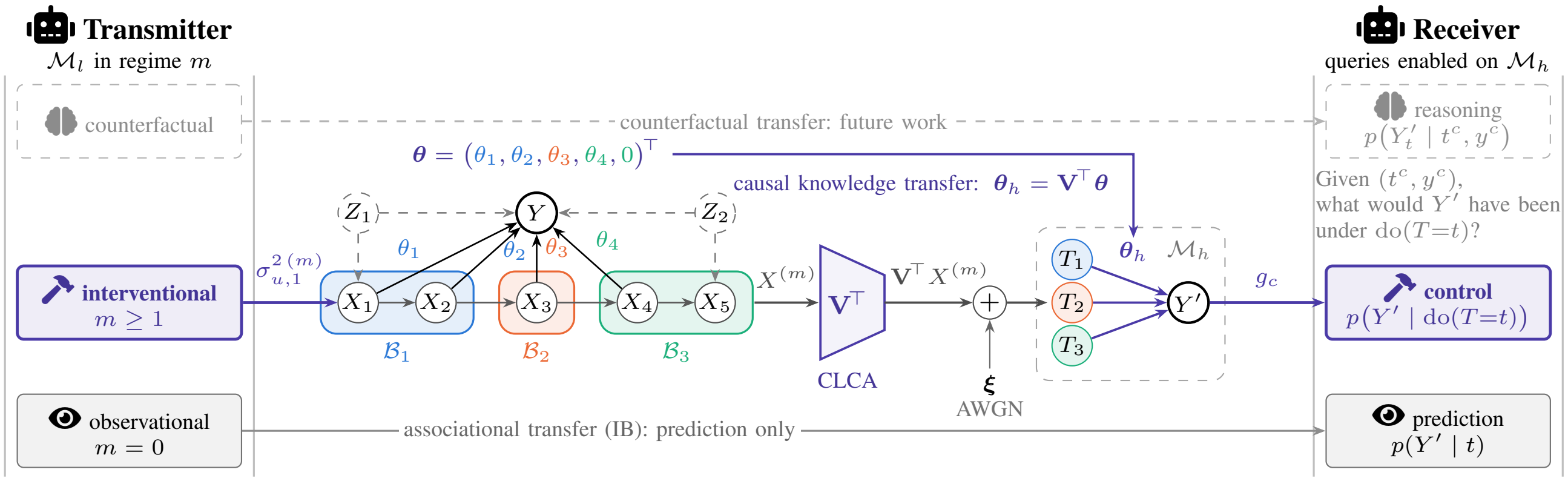
\begin{figure*}[t]
  \centering
  \definecolor{blkA}{HTML}{2A78D6}
\definecolor{blkB}{HTML}{EB6834}
\definecolor{blkC}{HTML}{1BAF7A}
\definecolor{caus}{HTML}{4A3AA7}
\begin{tikzpicture}[
  font=\footnotesize, >={Stealth[length=4pt]},
  var/.style={circle, draw=black!70, fill=white, inner sep=0pt, minimum size=0.44cm, font=\scriptsize},
  lat/.style={var, dashed, draw=black!55},
  edge/.style={->, draw=black!65, line width=0.5pt},
  rung/.style={rounded corners=2pt, minimum width=2.45cm, minimum height=0.80cm,
               align=center, inner sep=1pt, font=\scriptsize},
  rObs/.style={rung, draw=black!55, fill=black!5},
  rDo/.style={rung, draw=caus, line width=0.9pt, fill=caus!9, text=caus!90!black},
  rCf/.style={rung, draw=black!30, dashed, fill=white, text=black!45},
  hull/.style={rounded corners=5pt, line width=0.6pt},
]
\def\yO{-0.60}\def\yD{0.80}\def\yC{2.78}
\foreach \xc in {1.2, 15.50}{
  \draw[black!25, line width=0.6pt] (\xc-1.36,\yO-0.50) -- (\xc-1.36,\yC+0.50);
  \draw[black!25, line width=0.6pt] (\xc+1.36,\yO-0.50) -- (\xc+1.36,\yC+0.50);
}
\node[rCf]  (tC) at (1.2,\yC) {{\small\faBrain}\ counterfactual};
\node[rDo]  (tD) at (1.2,\yD) {{\small\faHammer}\ \textbf{interventional}\\ $m\geq 1$};
\node[rObs] (tO) at (1.2,\yO) {{\small\faEye}\ observational\\ $m=0$};
\node[align=center, font=\small] at (1.2,3.68) {{\large\faRobot}\;\textbf{Transmitter}\\[-1pt]\scriptsize $\mathcal{M}_l$ in regime $m$};
\node[rCf]  (rC) at (15.50,\yC) {{\small\faBrain}\ reasoning\\ $p\big(Y'_{t}\mid t^{c},y^{c}\big)$};
\node[anchor=north, yshift=-3pt, align=left, font=\scriptsize, text=black!50, inner sep=0pt] at (rC.south)
  {Given $(t^{c},y^{c})$, \\what would $Y'$ have been\\ under $\mathrm{do}(T{=}t)$?};
\node[rDo]  (rD) at (15.50,\yD) {{\small\faHammer}\ \textbf{control}\\ $p\big(Y'\mid\mathrm{do}(T{=}t)\big)$};
\node[rObs] (rO) at (15.50,\yO) {{\small\faEye}\ prediction\\ $p(Y'\mid t)$};
\node[align=center, font=\small] at (15.50,3.68) {{\large\faRobot}\;\textbf{Receiver}\\[-1pt]\scriptsize queries enabled on $\mathcal{M}_h$};

\draw[black!45, line width=0.6pt, ->] (tO.east) -- (rO.west)
  node[pos=0.33, fill=white, inner sep=1.5pt, font=\scriptsize, text=black!60]
  {associational transfer (IB): prediction only};
\draw[black!30, dashed, line width=0.6pt, ->] (tC.east) -- (rC.west)
  node[pos=0.5, fill=white, inner sep=1.5pt, font=\scriptsize, text=black!45] {counterfactual transfer: future work};

\begin{scope}[xshift=0.45cm]
\fill[blkA!12, draw=blkA, hull] (2.84,0.46) rectangle (4.51,1.14);
\fill[blkB!12, draw=blkB, hull] (4.79,0.46) rectangle (5.61,1.14);
\fill[blkC!12, draw=blkC, hull] (5.89,0.46) rectangle (7.56,1.14);
\node[font=\scriptsize, text=blkA] at (3.68,0.26) {$\mathcal{B}_1$};
\node[font=\scriptsize, text=blkB] at (5.20,0.26) {$\mathcal{B}_2$};
\node[font=\scriptsize, text=blkC] at (6.73,0.26) {$\mathcal{B}_3$};
\node[var] (x1) at (3.25,\yD) {$X_1$};
\node[var] (x2) at (4.10,\yD) {$X_2$};
\node[var] (x3) at (5.20,\yD) {$X_3$};
\node[var] (x4) at (6.30,\yD) {$X_4$};
\node[var] (x5) at (7.15,\yD) {$X_5$};
\node[lat] (z1) at (3.25,1.78) {$Z_1$};
\node[var, draw=black, line width=0.8pt] (y) at (5.20,1.78) {$Y$};
\node[lat] (z2) at (7.15,1.78) {$Z_2$};
\draw[edge] (x1) -- (x2); \draw[edge] (x2) -- (x3);
\draw[edge] (x3) -- (x4); \draw[edge] (x4) -- (x5);
\draw[edge, draw=black] (x1) -- (y) node[pos=0.38, above left=-1pt, font=\scriptsize, text=blkA] {$\theta_1$};
\draw[edge, draw=black] (x2) -- (y) node[pos=0.62, right=-1pt, font=\scriptsize, text=blkA] {$\theta_2$};
\draw[edge, draw=black] (x3) -- (y) node[pos=0.72, right=-1pt, font=\scriptsize, text=blkB] {$\theta_3$};
\draw[edge, draw=black] (x4) -- (y) node[midway, above right=-1pt, font=\scriptsize, text=blkC] {$\theta_4$};
\node[font=\scriptsize, text=caus!90!black] (thl) at (5.20,2.42)
  {$\boldsymbol{\theta}=\big(\textcolor{blkA}{\theta_1},\textcolor{blkA}{\theta_2},\textcolor{blkB}{\theta_3},\textcolor{blkC}{\theta_4},\textcolor{blkC}{0}\big)^{\!\top}$};
\draw[edge, dashed, draw=black!50] (z1) -- (x1); \draw[edge, dashed, draw=black!50] (z1) -- (y);
\draw[edge, dashed, draw=black!50] (z2) -- (x5); \draw[edge, dashed, draw=black!50] (z2) -- (y);
\draw[->, caus, line width=0.9pt] (tD.east) -- (x1.west)
  node[midway, above=1pt, font=\scriptsize] {$\sigma^{2\,(m)}_{u,1}$};

\draw[->, black!70, line width=0.7pt] (7.58,\yD) -- (8.28,\yD) node[midway, above=1pt, font=\scriptsize]{$X^{(m)}$};
\draw[fill=caus!6, draw=caus, line width=0.7pt] (8.3,0.18) -- (9,0.50) -- (9,1.10) -- (8.3,1.42) -- cycle;
\node[text=caus!90!black] at (8.6,\yD) {$\mathbf{V}^{\!\top}$};
\node[font=\scriptsize, text=caus!90!black] at (8.6,-0.05) {CLCA};
\node[circle, draw=black!70, inner sep=0pt, minimum size=0.36cm] (sum) at (10.15,\yD) {$+$};
\draw[->, black!70, line width=0.7pt] (9,\yD) -- (sum.west)
  node[midway, above=2pt, font=\scriptsize] {$\quad\mathbf{V}^{\!\top}X^{(m)}$};
\draw[->, black!60] (10.15,0.08) -- (sum.south);
\node[font=\scriptsize] at (10.15,-0.10) {$\boldsymbol{\xi}$};
\node[font=\scriptsize, text=black!55] at (10.15,-0.36) {AWGN};
\draw[black!35, dashed, rounded corners=4pt] (10.66,-0.05) rectangle (12.72,1.62);
\node[font=\scriptsize, text=black!55, anchor=north east] at (12.70,1.60) {$\mathcal{M}_h$};
\node[var, draw=blkA, fill=blkA!12] (t1) at (11.05,1.27) {$T_1$};
\node[var, draw=blkB, fill=blkB!12] (t2) at (11.05,\yD)  {$T_2$};
\node[var, draw=blkC, fill=blkC!12] (t3) at (11.05,0.33) {$T_3$};
\draw[->, black!70, line width=0.7pt] (sum.east) -- (10.78,\yD);
\node[var, draw=black, line width=0.8pt] (yp) at (12.32,\yD) {$Y'$};
\draw[->, caus, line width=0.7pt] (t1) -- (yp);
\draw[->, caus, line width=0.7pt] (t2) -- (yp);
\draw[->, caus, line width=0.7pt] (t3) -- (yp);
\node[font=\scriptsize, text=caus, inner sep=1pt] (thh) at (11.72,1.36) {$\boldsymbol{\theta}_h$};
\draw[->, caus, line width=0.9pt] (yp.east) -- (rD.west) node[midway, above=1pt, font=\scriptsize] {$g_c$};

\end{scope}
\draw[->, caus, line width=0.7pt] (thl.east) -| (thh.north)
  node[pos=0.27, below=1pt, font=\scriptsize, text=caus!90!black]
  {causal knowledge transfer:\; $\boldsymbol{\theta}_h=\mathbf{V}^{\!\top}\boldsymbol{\theta}$};
\end{tikzpicture}
  \caption{Causal-SC system. The tx has a low-level SCM $\mathcal{M}_l$ in regime $m$, either observational ($m=0$) or interventional ($m\geq 1$), and encodes $X^{(m)}$ through the CLCA $\mathbf{V}^{\top}$, whose structure matrix $\mathbf{S}$ pools the blocks $\mathcal{B}_j$. Over an AWGN channel, the rx receives $T^{(m)}$ and, by causal consistency, inherits the high-level causal effects $\boldsymbol{\theta}_h=\mathbf{V}^{\top}\boldsymbol{\theta}$: interventional queries (control) become available, beyond the prediction enabled by associational compression. Counterfactual transfer is left for future work.}
  \label{fig:system}
  \vspace{-8pt}
\end{figure*}

\section{System Model and Problem Formulation}
\label{sec:system}

We consider a point-to-point SC
system, depicted in Fig.~\ref{fig:system},
wherein a transmitter (tx) observes a fine-grained 
representation of a given environment and seeks to convey 
causally relevant information embedded therein to an intended 
receiver (rx) over a noisy wireless channel.
The ultimate objective is to enable control 
about the received semantic message at the receiver side.
\noindent The observed system is modeled as a fine-grained 
SCM \!$\mathcal M_l\!=\!\langle\mathcal U_l,\mathcal X_l,
\mathcal F_l,P_{\mathcal U_l}\rangle$ with associated 
ADMG $\overline{\mathcal G}_{\mathcal M_l}$
(cf. Sec.\!~\ref{sec:background}).
The set of endogenous variables $\mathcal X_l$ comprises
$n_l$ observed real-valued variables, collected into the 
random vector $\!X\!=\!(X_1,\ldots,X_{n_l})\!^\top$,
and a subset $\mathcal Z\!\subset\!\mathcal X_l$ of latent 
confounders, collected into the random vector
$Z\!=\!(Z_1,\!\ldots\!,Z_{|\mathcal Z|})\!^\top\!\sim\!\mathcal N(\mathbf 0,\boldsymbol\Sigma_z)$. 
\noindent Unlike a passive sensing terminal, the transmitter
is endowed with interventional capabilities, allowing it to 
actively query the environment by modifying the natural causes 
governing the observed variables.

\noindent Specifically, the tx perform interventions
under a finite family of regimes, indexed by 
$m\!\in\!\{1,\ldots,M\}$, while we write $m\!=\!0$ for the
observational regime.
Then, each observed endogenous variable 
obeys the following structural equation
\begin{equation}
    X_i^{(m)}\!=\!
    \sum\nolimits_{j\in\mathcal Pa^{(m)}(i)}
    a_{ij}^{(m)}X_j^{(m)}
    +\sum\nolimits_{k\in\mathcal Z^{(m)}(i)}
    b_{ik}^{(m)}Z_k
    +U_i^{(m)}
    \label{eq:generative_model_endogenous_var}
\end{equation}
where $\mathcal Pa^{(m)}(i)$ and $\mathcal Z^{(m)}(i)$
index the observed and latent parents of $X_i$
under regime $m$, respectively.
The coefficients $a_{ij}^{(m)},
b_{ik}^{(m)}\!\in\!\mathbb R$ characterize the
corresponding structural dependencies, while
$U\!^{(m)}\!=\!(U_1\!^{(m)},\ldots,U_{n_l}\!^{(m)})^\top
\!\sim\!\mathcal N(\mathbf 0,\boldsymbol\Sigma_u\!^{(m)})$
collects the additive exogenous noise variables associated 
with the observed endogenous variables.
The random vectors $Z$ and $U^{(m)}$ 
are mutually independent, with diagonal covariance matrices
$\boldsymbol\Sigma_z$ and $\boldsymbol\Sigma_u^{(m)}$, 
respectively, where
$\boldsymbol\Sigma_u^{(m)}\!=\!
\operatorname{diag}(\sigma_{u,1}^{2(m)},\ldots,
\sigma_{u,n_l}^{2(m)})$,
thereby yielding a jointly Gaussian setting for the observed endogenous variables.

\noindent Collecting the structural coefficients into
$\mathbf A^{(m)}\!\in\!\mathbb R^{n_l\times n_l}$
and $\mathbf B^{(m)}\!\in\!\mathbb R^{n_l\times|\mathcal Z|}$,
and defining the regime-dependent mixing matrix
$\mathbf M_m\!\triangleq\!
(\mathbf I_{n_l}\!-\!\mathbf A^{(m)})^{-1}$,
\eqref{eq:generative_model_endogenous_var} reads in matrix 
form as:
\vspace{-0.1 cm}
\begin{equation}
     X^{(m)}=\mathbf M_m\left(
    \mathbf B^{(m)} Z
    +U^{(m)}\right).
    \label{eq:scm_matrix}
\end{equation}
\noindent Consequently, the covariance matrix of the observed 
endogenous variables boils down to:
\begin{equation}
\begin{aligned}
    \boldsymbol\Sigma_x^{(m)}
    =\mathbf M_m\big(
    &\mathbf B^{(m)}\boldsymbol\Sigma_z
    (\mathbf B^{(m)})^\top 
    +\boldsymbol\Sigma_u^{(m)}
    \big)\mathbf M_m^\top.
\end{aligned}
\label{eq:cov_l}
\end{equation}

\vspace{-0.1 cm}
\noindent The tx also observes realizations of a 
target variable $Y$, whose causal dependencies 
is governed by the structural equation
\vspace{-0.1 cm}
\begin{equation}
    Y^{(m)}=\boldsymbol\theta^\top\mathbf X^{(m)}
    +\boldsymbol\gamma^\top\mathbf Z+U_y,
    \label{eq:target_vectorized_equation}
\end{equation}
where $\boldsymbol\theta\in\mathbb R^{n_l}$ denotes the
low-level causal-effect vector of the observed endogenous 
variables on the target, with $\theta_j\!=\!0$ whenever
$X_j$ is not a causal parent of $Y$, while
$\boldsymbol\gamma\in\mathbb R^{|\mathcal Z|}$ collects the
loadings of 
confounders.
Both $\bm \theta$ and $\bm \gamma$ are unknown.
The exogenous noise $U_y\!\sim\!\mathcal N(0,\sigma_y^2)$
is independent of the exogenous variables of $\mathcal M_l$.
\noindent We further introduce the following blanket assumption:

\vspace{-0.1 cm}

\begin{assumption}
\label{ass:y_as_sink}
The target variable $Y$ is a sink node of $\overline{\mathcal{G}_{\mathcal M}}$ such that $Y\!\notin\! \mathcal{P}a(i)$ for every $i\!\in\!\{1,\!\dots,n_l\}$ and every $m$-th interventional regime, and does not act on any latent confounder. Furthermore, interventions are restricted to the endogenous variables, and never directly act on $Y$, such that its structural mechanism in \eqref{eq:target_vectorized_equation} is preserved. 
\end{assumption}
\vspace{-0.1 cm}

\noindent Under Assumption~\ref{ass:y_as_sink},
we consider two types of soft interventions, 
which affect $\boldsymbol\Sigma_x^{(m)}$ in 
\eqref{eq:cov_l} differently: \textit{mechanism} 
interventions modify the structural coefficients in 
$\mathbf A^{(m)}$, $\mathbf B^{(m)}$, whereas
\textit{variance}-only interventions act solely on the 
covariance $\boldsymbol\Sigma_u^{(m)}$ of the exogenous 
noise $U^{(m)}$, preserving the underlying 
causal mechanisms.

\noindent The system described so far 
represents a physically informed system, such as an 
antenna propagation array, where mechanism interventions 
involve altering the parameters of the array elements, 
whereas variance-only interventions correspond to operating 
regimes characterized by different thermal noise levels, 
while preserving the underlying electromagnetic response.

\noindent Furthermore, exploiting (\ref{eq:scm_matrix}, \ref{eq:target_vectorized_equation}), the cross-covariance 
between the observed low-level variables and the target 
reads as
\begin{equation}
    \boldsymbol{\Sigma}_{xy}^{(m)}
    =
    \boldsymbol{\Sigma}_{x}^{(m)}\boldsymbol{\theta}
    +\mathbf M_m\mathbf B^{(m)}
    \boldsymbol{\Sigma}_z\boldsymbol{\gamma},
    \label{eq:low_level_cross_covariance_ly}
\end{equation}
\noindent where the second term on the right-hand side 
accounts for the confounding contribution through unobserved 
backdoor paths.

\noindent Building on the CLCA framework introduced
in Sec.~\ref{sec:background}, the transmitter employs 
the abstraction mapping $\mathbf V\!\in\!\mathbb{R}^{n_l \times n_h}$,
with $\mathbf V\in\mathrm{St}(n_l,n_h)$,
to encode the observed low-level variables into a coarse 
representation, while preserving their causal effects 
on the target, encoded by $\boldsymbol\theta$.
The resulting abstracted representation is transmitted over an
additive white Gaussian noise (AWGN) channel, yielding
\vspace{-0.1 cm}
\begin{equation}
     T^{(m)}
    =\mathbf V^\top X^{(m)}+\boldsymbol\xi,
    \label{eq:received_signal}
\end{equation}
where $\boldsymbol\xi\sim\mathcal N(
\mathbf 0,\sigma_\xi^2\mathbf I_{n_h})$ denotes the channel 
noise, assumed independent of all endogenous and exogenous
variables of $\mathcal M_l$.
Under each $m$-th regime, the received signal is normally 
distributed with covariance
$\boldsymbol\Sigma_t^{(m)}
\!=\!\mathbf V^\top\boldsymbol\Sigma_x^{(m)}\mathbf V
+\sigma_\xi^2\mathbf I_{n_h}$.

\noindent The receiver exploits \eqref{eq:received_signal} 
to perform causal control over the target variable,
quantized into $K$ application-specific alert states as 
$Y'\!\triangleq\!\sum_{k=1}^{K}
\!k\,\mathds{1}\{r_{k-1}\!<\!Y\!\leq\!r_k\}$, 
with known thresholds 
$r_0\!<\!\cdots\!<\!r_K\!=\!\infty$.
\noindent Finally, given the received signal, the receiver 
employs a causal decoder $g_c\!:\!\mathbb{R}^{n_h}\!\rightarrow\! \mathbb{R}^K$, mapping the received 
representation into a probability vector over the $K$ alert 
states, with entries
\begin{equation}
    [g_c(t^{(m)})]_k \!=\!
    p\left(Y'=k\!\mid\!
    \mathrm{do}(T\!=\! t^{(m)})\right)
    \ \ k\in\{1,\ldots,K\},
    \label{eq:causal_decoder_oracle}
\end{equation}
to predict and control different alert states associated with $Y$ in \eqref{eq:target_vectorized_equation}. 
\noindent Within the proposed communication system, unlike information-theoretic redundancy removal~\cite{cover1999elements}, the abstraction may lose information but must not discard directions along which $X$ directly affects the target $Y$. 
\noindent This motivates the following definition.
\vspace{-0.15 cm}
\begin{definition}[\textbf{Consistent Causal Abstraction}]
Consider a low-level SCM $\mathcal M_l$, an associated 
target variable $Y$ satisfying Assumption~\ref{ass:y_as_sink},
and an abstraction mapping 
$\!v\!:\!\mathbb R^{n_l}\!\rightarrow\!\mathbb R^{n_h}$.
The abstraction is said to be causally \textit{consistent} 
with respect to $Y$ if, for any pair 
of low-level intervention protocols
$\!x_1, x_2\!\in\!\mathbb R^{n_l}$:
\begin{equation}
    \!v( x_1)\!=\!v( x_2)
    \!\Rightarrow\!\
    p(Y\!\mid\!\mathrm{do}( X\!=\! x_1))\!=\!p(Y\!\mid\!\mathrm{do}( X\!=\! x_2)).
    \label{eq:causal_consistency_def}
\end{equation}
\end{definition}

\noindent In words, low-level interventions that are 
indistinguishable at the coarse level must induce identical 
interventional distributions of the target variable.
\noindent Under Assumption~\ref{ass:y_as_sink}, the interventional 
distribution $p(Y\!\mid\!\mathrm{do}(X=\mathbf{x}))$ is Gaussian 
with mean $\boldsymbol{\theta}^{\top}\mathbf{x}$ and 
variance 
$\boldsymbol{\gamma}^{\top}\boldsymbol{\Sigma}_z
\boldsymbol{\gamma}+\sigma_y^2$. Hence, for a linear abstraction 
$v(\mathbf{x})\!=\!\mathbf{V}^{\top}\mathbf{x}$, causal consistency 
requires that 
$\boldsymbol{\theta}^{\top}(\mathbf{x}_1\!-\!\mathbf{x}_2)\!=\!0$ 
whenever $\mathbf{x}_1\!-\!\mathbf{x}_2\!\in\!\ker(\mathbf{V}^{\top})$, 
yielding the necessary and sufficient condition
$\boldsymbol{\theta}\in\operatorname{Im}(\mathbf{V})$.
Hence, a causally consistent abstraction must preserve information along all directions that causally affect the target $Y$.
\noindent Accordingly, for a given bottleneck dimension 
$n_h\!<\!n_l$, the problem of finding a consistent abstraction boils down to: 
\vspace{-0.1 cm}
\begin{equation}
\begin{aligned}
    \mathrm{find}\quad
    &\mathbf V\in \mathrm{St}(n_l, n_h) \quad \mathrm{s.t.} \quad \bm \theta\in\operatorname{Im}(\mathbf V)\,.
\end{aligned}
\tag{P1}
\label{eq:causal_abstraction_problem}
\end{equation}

\noindent The main challenge in solving
\eqref{eq:causal_abstraction_problem} stems from the fact 
that the low-level causal-effect vector $\boldsymbol\theta$ 
and the set of causal parents of $Y$ are unknown to the 
transmitter-receiver side and, due to the presence of latent 
confounders and backdoor paths, cannot in general be 
identified from observational data alone.

\noindent To address this challenge, in the sequel we 
specialize \eqref{eq:causal_abstraction_problem} to 
constructive mappings within the CLCA framework, 
analytically deriving its solution by exploiting the 
information gathered across multiple interventional regimes.
\vspace{-0.15 cm}
\section{Problem solution}
\label{sec:CLCA}
To solve problem \eqref{eq:causal_abstraction_problem} we follow \cite{dacunto2025calsep,d2026learning} and parametrize accordingly the CLCA matrix as
\vspace{-0.15 cm}
\begin{equation}
\mathbf{V}=\mathbf{S}\odot{\mathbf{V}},   \label{eq:clca_parametrization}
\end{equation}
\noindent where $\!\odot\!$ denotes the Hadamard product, 
$\mathbf{S}\!\in\!\{0,1\}^{n_l\times n_h}$ is the structure matrix 
encoding the pooling operator of the low-level variables into 
their coarsened representation $T$, and 
${\mathbf{V}}\!\in\!\mathbb{R}^{n_l\times n_h}$ is a learnable 
mapping between the low- and high-level values, encoding the coefficients through which 
the pooled variables are 
aggregated. By constructivity, 
each row of $\mathbf{S}$ contains exactly one nonzero entry, 
while each column contains at least one nonzero entry.
\vspace{-0.03 cm}
\begin{assumption}
The structure matrix $\mathbf{S}$ is assumed to be known a priori, 
as it encodes domain-specific knowledge of the underlying physical 
observed system.
\end{assumption}
\vspace{-0.03 cm}
\noindent Owing to the disjoint column supports induced by the structure 
matrix $\mathbf{S}$, the columns of $\mathbf{V}$ are mutually 
orthogonal by construction. Consequently, the Stiefel constraint 
imposed by SEP reduces to independent column-wise normalization 
constraints, such that
$\|\mathbf{v}_j\|_2=1,
    \forall j\in\{1,\ldots,n_h\}$, 
where $\mathbf{v}_j$ denotes the $j$-th column of $\mathbf{V}$. 
Under this setting, the following result provides a closed-form 
characterization of the causally consistent 
abstraction.

\vspace{-0.15 cm}
\begin{theorem}
\label{thm:optimal_clca}
Consider a CLCA with
structure matrix $\mathbf{S}\in\{0,1\}^{n_l\times n_h}$.
Let $\mathcal{B}_j\triangleq
\{i\in\{1,\ldots,n_l\}:S_{ij}=1\}$
denote the set of indices of the low-level variables pooled
into the $j$-th abstraction block, and let
$\boldsymbol{\theta}_{\mathcal{B}_j}$ collect their
associated causal effects on the target variable $Y$.
Assuming $\boldsymbol{\theta}_{\mathcal{B}_j}\neq\mathbf{0}$
for every $j\in\{1,\ldots,n_h\}$, the abstraction is causally
consistent if: 
\vspace{-0.2 cm}
\begin{equation}
    V_{ij}^{\star} =
    \begin{cases}
        \displaystyle
        \pm\frac{\theta_i}
        {\|\boldsymbol{\theta}_{\mathcal{B}_j}\|_2},
        & i\in\mathcal{B}_j,\\[6pt]
        0, & \text{otherwise}.
    \end{cases}
    \label{eq:optimal_clca}
\end{equation}
Moreover, the high-level causal-effect 
$\boldsymbol{\theta}_h^\star\!\in\!\mathbb{R}^{n_h}$ reads as
\vspace{-0.15 cm}
\begin{equation}
    \boldsymbol{\theta}_h^\star
    =(\mathbf{V}^\star)^\top\boldsymbol{\theta},
    \label{eq:high_level_causal_effect}
\end{equation}
Hence, an optimal abstraction valorization matrix and the
induced high-level causal-effect vector are uniquely
determined up to an independent sign ambiguity per
abstracted block.
\end{theorem}
\vspace{-0.4 cm}

\begin{proof}
By definition of $\operatorname{Im}(\mathbf{V})$,
causal consistency holds if and only if there exists
a vector $\boldsymbol{\theta}_h\in\mathbb{R}^{n_h}$ such that
\vspace{-0.1 cm}
\begin{equation}
    \boldsymbol{\theta}=\mathbf{V}\boldsymbol{\theta}_h.
    \label{eq:consistency_beta}
\end{equation}

By constructivity, \eqref{eq:consistency_beta} reduces
block-wise to $\theta_i\!=\!\theta_{h,j}V_{ij}$,
for every $i\in\mathcal{B}_j$. 
Combining with $\|\mathbf{v}_j\|_2=1$ yields
    $\|\boldsymbol{\theta}_{\mathcal{B}_j}\|_2^2
    =\theta_{h,j}^2\sum\nolimits_{i\in\mathcal{B}_j}V_{ij}^2
    \triangleq \theta_{h,j}^2$,
from which \eqref{eq:optimal_clca} follows.
Finally, left-multiplying \eqref{eq:consistency_beta}
by \!$(\mathbf{V}^\star)\!^\top$ and exploiting the
orthonormality of its columns yields
\begin{equation}
    (\mathbf{V}^\star)^\top\boldsymbol{\theta}
    =
    (\mathbf{V}^\star)^\top
    \mathbf{V}^\star
    \boldsymbol{\theta}_h^\star
    =\boldsymbol{\theta}_h^\star,
\end{equation}
thereby establishing \eqref{eq:high_level_causal_effect}.
\end{proof}

\vspace{-0.15 cm}
\vspace{-0.05 cm}
\noindent Hence, for a prescribed pooling, each abstracted block is weighted by the causal effects of its members on the target $Y$, irrespective of their mutual causal relations, and learning a consistent CLCA boils down to identifying $\bm \theta$ at the communication end-points.
\noindent We
introduce the following assumption:
\begin{assumption}
\label{ass:variance_only}
The interventional regimes used to learn the abstraction are variance-only.
\end{assumption}

\noindent Hence, the confounding term in \eqref{eq:low_level_cross_covariance_ly} is regime invariant, and 
the tx can isolate $\bm{\theta}$ through the sensitivity matrices
\begin{equation}
\begin{aligned}
\Delta\mathbf{\Sigma}_{x}^{(m)}
&\triangleq \mathbf{\Sigma}_{x}^{(m)}\!-\!\mathbf{\Sigma}_{x}^{(0)},
\quad
\Delta\mathbf{\Sigma}_{xy}^{(m)}
\triangleq \mathbf{\Sigma}_{xy}^{(m)}-\mathbf{\Sigma}_{xy}^{(0)},
\end{aligned}
\end{equation}
where $(0)$ denotes the observational regime.
Evaluating \eqref{eq:low_level_cross_covariance_ly} under the 
$m$-th and observational regimes and taking their difference 
eliminates the invariant confounding contribution, yielding 
the linear system:
\begin{equation}
\Delta\mathbf{\Sigma}_{xy}^{(m)} =
\Delta\mathbf{\Sigma}_{x}^{(m)}\boldsymbol{\theta},
\quad m\in\{1,\ldots,M\}.
\label{eq:theta_estimate_linear_system}
\end{equation}
Stacking the sensitivity matrices across regimes yields
$\Delta\mathbf{\Sigma}_{x}\!\in\!\mathbb{R}^{Mn_l\times n_l}$
and $\Delta\mathbf{\Sigma}_{xy}\!\in\!\mathbb{R}^{Mn_l}$.
Assuming sufficiently diverse interventional regimes such that
$\operatorname{rank}(\Delta\mathbf{\Sigma}_x)\!=\!n_l$,
the low-level causal-effect vector 
$\boldsymbol{\theta}\in\mathbb{R}^{n_l}$ is uniquely identifiable
and admits a closed-form least-squares estimate from
\eqref{eq:theta_estimate_linear_system}.
\noindent Analogously, the recipient estimates the induced high-level causal-effect
vector $\boldsymbol{\hat{\theta}}_h$ by exploiting the sensitivity
matrices $\Delta\mathbf{\Sigma}_{t}^{(m)}$ and
$\Delta\mathbf{\Sigma}_{ty}^{(m)}$, associated with the received
coarse-grained representation $\mathbf t^{(m)}$.
\noindent Building upon the consistent abstraction derived above, we next characterize the corresponding causal decoder.


\noindent \textbf{Invariant causal decoder.}
\noindent Exploiting the high-level causal-effect vector
in \eqref{eq:high_level_causal_effect}, the structural
equation of the target variable can be expressed in terms
of the noisy representation available at the receiver as
\vspace{-0.15 cm}
\begin{align}
    Y
    =
    \boldsymbol{\hat \theta}_h^\top T
    +\boldsymbol{\gamma}^\top Z+U_y
    -\boldsymbol{\hat\theta}_h^\top\boldsymbol{\xi}.
    \label{eq:high_level_target_mechanism}
\end{align}
\noindent The Gaussianity of the underlying system
naturally yields an ordinal probit decoder function \eqref{eq:causal_decoder_oracle}, implemented
at the receiver using the high-level estimate
$\widehat{\boldsymbol{\theta}}_h$, that boils down to
\vspace{-0.1 cm}
\begin{equation}
    [g_c(t)]_k
    \!=
    \Phi\left(
    \frac{r_k-\widehat{\boldsymbol{\theta}}_h^\top
    t}{\widehat{s}}
    \right)\!-
    \Phi\left(
    \frac{r_{k-1}-\widehat{\boldsymbol{\theta}}_h^\top
    t}{\widehat{s}}
    \right)
\label{eq:causal_decoder}
\end{equation}
where $\Phi(\cdot)$ denotes the standard Gaussian cumulative
distribution function and $\hat{s}$ is the scale parameter
of the deployed causal decoder. 
Let $\varepsilon_c^{(m)}(\boldsymbol{\theta}_h)
\!\triangleq\!( Y^{(m)}-\boldsymbol{\theta}_h^\top
t^{(m)})$ denote the residual associated with the
high-level causal mechanism under regime $m$.
Then, the scale parameter of the deployed decoder can be
estimated by averaging the residual variances across
training regimes. 
\noindent Hence, the causal decoder is fully parametrized by the
estimated pair $(\hat{\boldsymbol{\theta}}_h,\hat{s})$.
Under exact causal consistency, i.e.,
$\boldsymbol{\theta}=\mathbf{V}^\star
\boldsymbol{\theta}_h^\star$, the residual reduces to
\begin{equation}
    \varepsilon_c^{(m)}(\boldsymbol{\theta}_h^\star)
    =\boldsymbol{\gamma}^\top Z+U_y
    -(\boldsymbol{\theta}_h^\star)^\top\boldsymbol{\xi}\,;
    \label{eq:causal_residual}
\end{equation}
which depends only on exogenous terms. 
The causal decoder is therefore invariant across interventional regimes.

\noindent In the sequel, we exploit the derived causal decoder to
formalize a control objective at
the recipient.
\vspace{-0.15 cm}
\section{Optimal Interventional Water-filling}
Beyond purely predictive tasks, the proposed framework enables the recipient to perform causal control by intervening on the coarse received message. Specifically, given the received signal $t\!\in\!\mathbb{R}^{n_h}$
in \eqref{eq:received_signal},
denote $t_0$ a candidate post-intervention value, with $t_0\!-\!t$
representing the induced modification. The receiver seeks
the minimum-cost intervention that triggers the alert state
$y'\!=\!K$, with prescribed confidence $\rho\!\in\!(0,1)$
according to the learned causal decoder, such that:
\vspace{-0.1 cm}
\begin{equation}
\begin{aligned}
\widehat{t}_0^\star &=
\arg\min_{t_0\in\mathbb{R}^{n_h}}
\frac{1}{2}\|t_0-t\|_{\mathbf{Q}}^2\\
&\mathrm{s.t.}\quad
[g_c(t_0)]_K\geq\rho,\quad
\underline{t}_0\preceq t_0
\preceq\overline{t}_0\,.
\end{aligned}
\label{eq:control_problem}
\end{equation}
Here $\mathbf{Q}=\mathrm{diag}(q_1,\ldots,q_{n_h})\succ0$
induces a weighted norm
reflecting block-wise intervention costs, while the box constraints enforce physically admissible values of the high-level
variables.
Inverting the causal probit in \eqref{eq:causal_decoder},
the probabilistic constraint reduces to an affine constraint as
$\widehat{\theta}_h^\top t_0\geq b_\rho$, with
$b_\rho\triangleq r_{K-1}+\widehat{s}\Phi^{-1}(\rho)$.
Hence, \eqref{eq:control_problem} reduces to a weighted
Euclidean projection, admitting
the water-filling (WF) solution:
\vspace{-0.1 cm}
\begin{equation}
\widehat{t}_{0,j}^\star =
\left[
t_j+\lambda^\star
\frac{\widehat{\theta}_{h,j}}{q_j}
\right]_{\underline{t}_{0,j}}^{\overline{t}_{0,j}},
\quad j\in\{1,\ldots,n_h\}\,;
\label{eq:causal_waterfilling}
\end{equation}
where $[x]_a^b\triangleq\min\{b,\max\{a,x\}\}$
denotes the clipping operator and $\lambda^\star\geq0$
is the Lagrange multiplier 
determined
via bisection. The WF solution thus allocates interventions
according to the estimated causal effects and their
associated costs. We denote by $t_0^\star$ the corresponding
oracle solution obtained using the ground-truth causal
parameters $(\theta^\star,s^\star)$.
\vspace{-0.1 cm}
\section{Numerical Results}
\label{sec:numerical_results}

\begin{figure}[!t]
    \centering
    \includegraphics[width=0.9\linewidth,
        trim={5.8mm 3.75mm 2.6mm 2.7mm},clip]
        {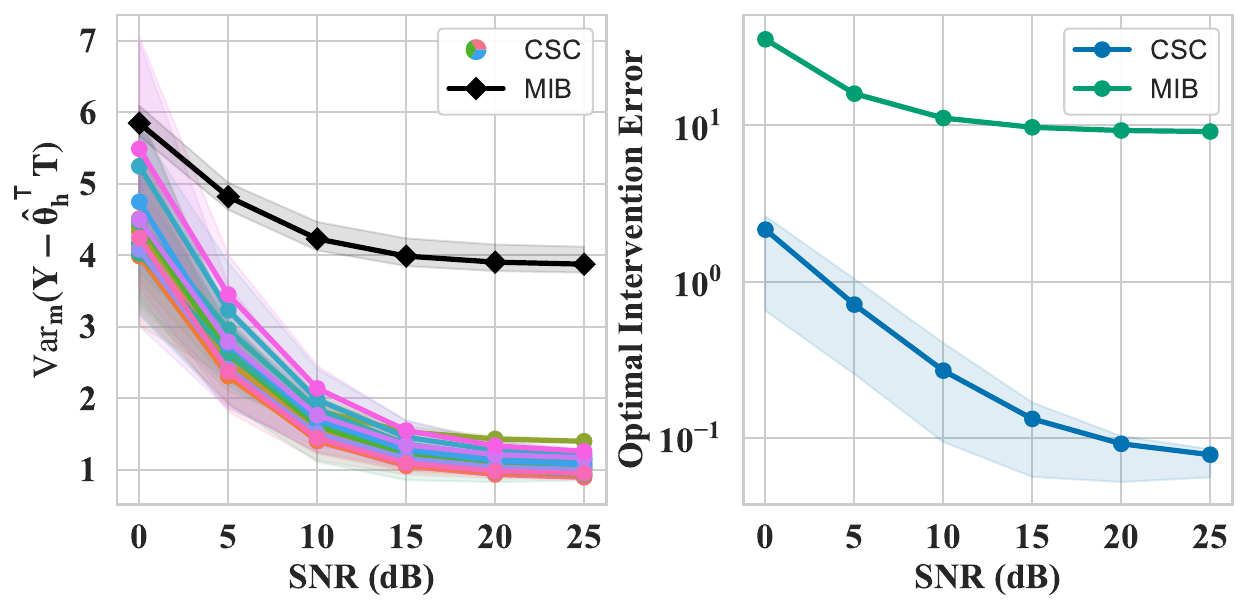}
    \caption{ Residual variance and down-stream interventional error.}
    \label{fig:intervention_errorvsSNR}
\end{figure}

We consider a synthetic SCM comprising $n_l\!=\!8$ observed endogenous variables and $|Z|\!=\!3$ latent confounders, with a fixed bottleneck dimension $n_h\!=\!3$. Training data are generated under variance-only interventions, whereas test data are generated under mechanism interventions, to assess the generalization capabilities of the proposed CSC under distribution shifts induced by changes in the structural dependencies encoded in $\B^{(m)}$ in \eqref{eq:scm_matrix}.
The proposed scheme is evaluated w.r.t. a 
\textit{Masked Gaussian IB} (MIB) baseline, whose linear precoder 
is parametrized as 
$\mathbf{A}\!=\!\mathbf{S}\odot\mathbf{A}$,
consistently with \eqref{eq:clca_parametrization}, thereby 
enforcing the same causally-aware pooling structure as CSC.
The precoder is learned by minimizing the Gaussian IB 
Lagrangian~\cite[Eq.~(6)]{chechik2003information} via gradient 
descent with respect to $\mathbf{A}$. The associated ordinal 
probit decoder follows from the Gaussian conditional 
distribution of $Y$ given $T$, with mere observational statistics given by the regression coefficients
$\boldsymbol{\varphi}\!=\!\boldsymbol{\Sigma}_t^{-1}
\boldsymbol{\Sigma}_{ty}$ and conditional variance
$s_{\mathrm{MIB}}^2\!=\!\boldsymbol\Sigma_y
\!-\!\boldsymbol{\Sigma}_{yt}\boldsymbol{\Sigma}_t^{-1}
\boldsymbol{\Sigma}_{ty}$.
Fig.~\ref{fig:intervention_errorvsSNR} reports the residual variance in \eqref{eq:causal_residual}
and the optimal intervention error
$\mathbb{E}[\|\widehat{t}_0^\star-t_0^\star\|_2^2]$ against the SNR.
Each colored curve in the left panel corresponds to a distinct test regime generated under mechanism interventions. The residual variance of the proposed CSC remains approximately invariant across unseen interventional regimes as channel impairments vanish. Notably, CSC consistently outperforms the MIB baseline 
in terms of intervention error. 
Indeed, it exploits interventional regimes 
to disentangle genuine causal effects from spurious correlation 
induced by latent confounders, thereby recovering the underlying 
causal mechanism governing the target variable, encoded by the fine-grained and coarse causal effects.
\vspace{-0.15 cm}
\section{Conclusions and Open Questions}
\label{sec:conclusions}
We proposed Causal Semantic Communication, an SC scheme grounded in CLCA,
enabling control at the receiver by preserving the causal
mechanisms governing a target variable. Numerical experiments
demonstrate improvements over control objectives w.r.t. a purely observational baseline. 
The proposed approach is 
prescriptive in nature, relying on prior knowledge of the 
underlying physical system encoded in the pooling matrix, 
enforcing constructivity of the abstraction. 
Future research will address the learning of the pooling operator and extend the proposed framework to mechanism interventions. 
Together, they represent a necessary step towards a general-purpose, causal framework for SC, ultimately 
enabling counterfactual reasoning at the recipient.

\vspace{-0.1 cm}
\bibliographystyle{IEEEtran}
\bibliography{references_short}

\end{document}